\documentclass[reprint,aps,prd,superscriptaddress,preprintnumbers,nofootinbib]{revtex4-2}
\usepackage[utf8]{inputenc}
\usepackage[a4paper, total={7in, 9in}]{geometry}
\usepackage{amsmath}
\usepackage{amssymb}

\usepackage{enumerate}
\usepackage{tikz}
\usepackage[compat=1.1.0]{tikz-feynman}
\usepackage{feynmf}
\usepackage{slashed}
\usepackage{braket}
\usepackage{url}
\usepackage{natbib}
\usepackage{graphicx}
\usepackage{soul}
\usepackage[pdftex,bookmarks,linktocpage,pdfpagelabels,plainpages=false,hyperfigures,linkcolor=blue,citecolor=blue]{hyperref} %
\hypersetup{colorlinks=true}
\usepackage{mathrsfs}
\usepackage{cancel}
\usepackage[normalem]{ulem}
\usepackage{mathtools}

\usepackage{esdiff}
\usepackage{physics}
\usepackage{orcidlink}
\usepackage{appendix}

\newcommand{\ii}{\mathrm{i}}
\newcommand{\sv}{\langle \sigma v \rangle}

\begin{document}
\preprint{CETUP2026-017}
\author{Rouzbeh Allahverdi \orcidlink{0000-0002-7134-3989}}
\email{rouzbeh@unm.edu}
\affiliation{Department of Physics and Astronomy, University of New Mexico, Albuquerque, NM 87131,
USA}

\author{Cash Hauptmann \orcidlink{0000-0003-3054-6189}}
\email{cashhauptmann@arizona.edu}
\affiliation{Department of Physics, University of Arizona, Tucson, AZ 85721, USA}

\author{Peisi Huang \orcidlink{0000-0003-3360-2641}}
\email{peisi.huang@unl.edu}
\affiliation{Department of Physics and Astronomy, University of Nebraska, Lincoln, NE 68588, USA}

\title{Dark Matter Relic Abundance from a Late First-Order Phase Transition}

\begin{abstract}
    We propose a scenario in which the dark matter (DM) relic abundance is not tied to its present-day mass and annihilation cross section.
    In this scenario, thermal freeze-out of DM is followed by a first-order phase transition (FOPT) in a dark sector.
    The observed relic abundance is then set by the pre-FOPT annihilation cross section and the ratio of the DM masses before and after the transition, up to dilution from entropy released by the FOPT.
    As an explicit realization, we study Dirac fermion DM charged under a dark $U(1)^{\prime}$ that is broken by the FOPT, with kinetic mixing as the only portal to the Standard Model. Thermal equilibrium before freeze-out and current direct-detection limits confine the kinetic mixing to a viable window, and post-FOPT annihilation lies well below
    limits from DM indirect-detection searches.  
    The FOPT also sources a stochastic background of gravitational waves (GWs). We present benchmarks that fit the NANOGrav signal or lie within reach of LISA and THEIA, and show how a measured GW spectrum would imply lower bounds
    on DM masses.
\end{abstract}

\maketitle

\section{Introduction}
There exist various lines of evidence for the existence of dark matter (DM) in the Universe~\cite{Bertone:2004pz}. However, the identity of DM remains a major problem at the interface of cosmology and particle physics. An important question is how DM acquired its relic abundance, which is precisely inferred from cosmological measurements~\cite{Komatsu:2014ioa, Planck:2013pxb,Planck:2018nkj,Planck:2018vyg}. A widely studied mechanism to address this question is the ``WIMP miracle''~\cite{Jungman:1995df,Feng:2010gw,Arcadi:2024ukq} that employs thermal freeze-out of DM annihilation in a radiation-dominated Universe. In this framework, the relic abundance is tied to the mass and annihilation cross section of DM, and obtaining the correct value requires that the thermally averaged DM annihilation rate $\langle \sigma v \rangle$ take the nominal value $\sv_{\rm relic} \sim 10^{-26}$ cm$^3$ s$^{-1}$ at the time of freeze-out. However, the non-discovery of new physics around the weak scale and progressively tighter limits from direct~\cite{LZ:2024zvo} and indirect~\cite{Fermi-LAT:2015att,Fermi-LAT:2016uux} detection experiments have put the WIMP miracle under increasing scrutiny. 

In scenarios with nonstandard thermal histories~\cite{Allahverdi:2020bys,Batell:2024dsi}, 
the correct relic abundance may be obtained for smaller or larger values of $\langle \sigma v \rangle$ in various ways (for a review, see~\cite{Baer:2014eja}). In the case that $\langle \sigma v \rangle < \sv_{\rm relic}$, entropy generation at the end of an epoch of early matter domination (EMD) can yield an acceptable relic abundance via freeze-out~\cite{Giudice:2000ex,Erickcek:2015jza} or production at the end of EMD~\cite{Gelmini:2006pw,Allahverdi:2010rh}. If $\langle \sigma v \rangle > \sv_{\rm relic}$, production of DM and its residual annihilation at the end of EMD can result in the correct relic abundance~\cite{Kawasaki:1995cy,Moroi:1999zb}.
A different route makes use of a cosmological first-order phase transition (FOPT), in which bubbles of the new vacuum phase nucleate and expand until they fill the Universe, releasing latent heat into the plasma and sourcing gravitational waves (GWs).     

Cosmological phase transitions have been explored as a means of setting the DM relic abundance through several distinct mechanisms. A FOPT occurring after DM decouples can dilute a pre-existing relic through the entropy released as latent heat, rescuing otherwise overabundant thermal relics~\cite{Wainwright:2009mq,Hambye:2018qjv,Xiao:2022oaq,Roy:2022gop,Huang:2026qdc}.
A phase transition can also change the properties of DM after freeze-out so that the mass and annihilation channels today differ from those that fixed the abundance~\cite{Cohen:2008nb,Hashino:2021dvx,Adhikary:2024btd}; a sudden gain in mass can even trigger decoupling~\cite{Heurtier:2019beu}.
If DM acquires its mass in a FOPT after freeze-out, its abundance can be enhanced, which allows thermally under-produced DM to reach the observed relic density~\cite{Allahverdi:2024ofe}.
When the DM mass changes across the bubble wall, only particles with sufficient energy can enter the true vacuum, and this ``filtering'' sets the surviving abundance~\cite{Baker:2019ndr,Chway:2019kft}.
Relativistic bubble walls or wall collisions can instead produce heavy DM non-thermally~\cite{Falkowski:2012fb,Azatov:2021ifm,Giudice:2024tcp,Ai:2024ikj,Azatov:2024crd}, and FOPTs can also influence freeze-in production~\cite{Wong:2023qon,Benso:2025vgm}.
Lastly, DM particles trapped in the shrinking false-vacuum domains may be compressed into Fermi-balls, Q-balls, or nuggets, whose evolution determines the present-day abundance~\cite{Krylov:2013qe,Bai:2018dxf,Hong:2020est,Kawana:2022lba,Huang:2022him,Dent:2025lwe}.
In many of these scenarios, the same transition also sources a stochastic GW background, providing a link between relic abundance and GWs~\cite{Bringmann:2023iuz,Balan:2025uke}.

In contrast to filtering and non-thermal production, we propose a scenario in which DM freezes out in the unbroken phase of a standard radiation-dominated cosmology, and a subsequent late FOPT changes the DM mass and, with it, the annihilation cross section. The relic abundance is then no longer tied to the mass and annihilation cross section that DM has today. We determine the conditions under which this scenario yields the observed relic abundance while satisfying direct-detection constraints.

The mechanism we study requires only the following ingredients:
\begin{itemize}
    \item \textbf{Freeze-out before the FOPT.} The DM is in thermal contact with the Standard Model (SM) and freezes out through some annihilation channel, which fixes the number of DM particles per comoving volume and an abundance that can be above or below the observed value.
    \item \textbf{A scalar sector that sets the DM mass.} A FOPT in this sector breaks the dark symmetry after freeze-out and changes the DM mass, in either direction. It must also occur at a low enough temperature that the DM is not thermally produced again afterward.
    \item \textbf{Conserved number of DM particles.} The number of DM particles is unchanged through the FOPT. The final abundance is then set by the pre-transition annihilation cross section and the ratio of the DM masses. The entropy released as the transition completes does not alter the number of particles, but it further dilutes the abundance.
    \item \textbf{A common thermal bath after the transition.} The energy released by the FOPT is transferred to the SM-coupled plasma, which sets the reheating temperature, the dilution of the abundance, and the redshifting of the GW signal.
\end{itemize}

These ingredients fix the allowed transition temperatures, the dilution of the relic abundance, and the GW spectra independently of the DM species and of the portal connecting the dark sector to the SM. To obtain predictions for couplings and for laboratory constraints, we take kinetic mixing to be the only significant portal. This requires an abelian dark gauge symmetry $U(1)^{\prime}$ with a $Z'$ boson, DM charged under it, and a dark Higgs whose vacuum expectation value both breaks $U(1)^{\prime}$ and shifts the DM mass. We study a minimal realization of this setup with Dirac fermion DM, and discuss how the results change for other DM species.

In this realization, DM interactions with the SM particles, controlled by the mass and couplings of the dark gauge boson, are highly suppressed after the FOPT. As a result, the present-day annihilation cross section is sufficiently small to evade the limits from indirect-detection searches, including those from the cosmic microwave background (CMB). Thermal equilibrium before freeze-out and current direct-detection limits confine the kinetic mixing to a viable window. The FOPT also produces GWs that could be probed by upcoming detectors, thereby allowing us to test this scenario via its GW signal. We present benchmarks that fit the NANOGrav signal~\cite{NANOGrav:2023gor,NANOGrav:2023hde,NANOGrav2026KDE} or lie within reach of LISA~\cite{Caprini:2019egz,Robson:2018ifk} and THEIA~\cite{Garcia-Bellido:2021zgu}, and show how a measured GW spectrum would imply lower bounds on the DM masses.

The rest of this paper is organized as follows. In Sec.~\ref{sec:scenario}, we lay out the scenario and its cosmological history, and introduce a toy model as a concrete realization. Section~\ref{sec:relic_abundance} derives the relic abundance after the FOPT and the parameters of the toy model needed to reproduce the observed value. In Sec.~\ref{sec:PT_temperature}, we determine how low the FOPT temperature must be for DM not to be thermally produced again afterward. Sec.~\ref{sec:kinetic_mixing_constraints} bounds the kinetic-mixing portal using considerations from thermal equilibrium before freeze-out and direct-detection experiments. In Sec.~\ref{sec:benchmarks}, we present benchmark points, compute their GW spectra, and show how a measured GW signal would imply lower bounds on the DM masses. We conclude in Sec.~\ref{sec:conclusion}. Other toy models are described in Appendix~\ref{app:Toy}. Details on kinetic mixing and $Z$--$Z'$ mixing, on DM--nucleon couplings at zero momentum transfer, and on the GW spectral fits are given in Appendices~\ref{app:kinetic_mixing}, \ref{app:direct_detection}, and \ref{app:GW}, respectively.

\section{The Scenario and a Toy Model Realization
}
\label{sec:scenario}

We realize this scenario with a dark sector that possesses a $U(1)'$ gauge symmetry and interacts with the visible sector through kinetic mixing. It contains a gauge field $Z'$, a scalar field $\Phi$ charged under $U(1)'$, and the DM particle $\chi$. We first describe the cosmological history and then specify a toy model.

\subsection{Cosmological History}
\label{sec:cosmological_history}
The cosmological history in this scenario proceeds as follows:
\begin{enumerate}
    \setlength{\itemsep}{0pt}
    \setlength{\parsep}{0pt}
    \setlength{\topsep}{0pt}
    \item The $U(1)'$ symmetry is unbroken and $Z'$ is massless at high temperatures. The dark sector is in equilibrium with the visible sector at temperature $T$ as a result of kinetic mixing, and the DM number density $n_\chi \propto T^3$ as long as $T \gg m_\chi^0$, where $m_\chi^0$ is the DM mass before the FOPT.
    \item Once $T$ drops below $m_\chi^0$, DM annihilation keeps $n_\chi$ at its equilibrium value. Because $Z'$ is massless, annihilation proceeds mainly through $\overline{\chi} \chi \rightarrow Z' Z'$.
    \item Thermal freeze-out occurs around the temperature~\cite{Steigman:2012nb, Scherrer:1985zt, Jungman:1995df}
    \begin{equation}
        \label{eq:freeze-out_temperature}
        T_\mathrm{fo} \approx m_\chi^0 / 25
    \end{equation}
    and fixes the comoving DM number density. Depending on the value of $\sv$, this can correspond to DM overproduction or underproduction.
    \item A FOPT occurs at a temperature $T_\mathrm{PT}$ well below $T_\mathrm{fo}$ (Sec.~\ref{sec:PT_temperature}), leading to $\langle \Phi \rangle \neq 0$ and spontaneous breaking of $U(1)'$. It gives $Z'$ a mass and shifts the DM mass from $m_\chi^0$ to its present value $m_\chi$. By assumption, the comoving number of DM particles is unchanged, but for nonrelativistic DM the mass shift changes the energy density and therefore the relic abundance.
    \item The FOPT also produces GWs that could be detected by upcoming experiments, providing a complementary probe of the scenario. The energy released by the FOPT is transferred to the visible sector, reheating the plasma and diluting the DM abundance (Sec.~\ref{sec:DM_annihilation}).
\end{enumerate}
The relic abundance is therefore set by freeze-out before the transition, as modified by the DM mass change and the entropy release, rather than by the present-day annihilation cross section. In Sec.~\ref{sec:relic_abundance}, we identify the parameter space that reproduces the observed abundance.

\subsection{Toy Model}
\label{sec:toy_model}
As a toy model, we take $\chi$ to be a Dirac fermion with charge $Q'_\chi$ under $U(1)'$ and a vector coupling to $Z'$. We take $\Phi$ to be a complex scalar with charge $Q'_\Phi$ that breaks the $U(1)'$ symmetry through a FOPT. We also introduce a real gauge-singlet scalar $S$ that couples to $\chi$ through a Yukawa interaction with coupling $y$ and to $\Phi$ through a renormalizable portal.
The relevant Lagrangian terms are
\begin{align}
    \label{eq:Lagrangian}
    \mathcal{L} \supset & \; \ii \overline{\chi} \gamma^\mu D_\mu \chi
    - m_\chi^0 \overline{\chi} \chi
    - y S \overline{\chi} \chi \notag \\
    &+ |D_\mu \Phi|^2 + \tfrac{1}{2} (\partial_\mu S)^2 - V(\Phi, S)  \notag \\
    & - \tfrac{1}{4} Z'_{\mu\nu} Z'^{\mu\nu}
    - \frac{\sin(\epsilon)}{2} B_{\mu \nu} Z'^{\mu \nu} \, ,
\end{align}
where $D_\mu = \partial_\mu - \ii g' Q' Z'_\mu$ acts on a field of dark charge $Q'$, and $g'$ and $Z'_\mu$ are the gauge coupling and gauge field of $U(1)'$, respectively.
The field strengths are $X_{\mu\nu} \coloneqq \partial_\mu X_\nu - \partial_\nu X_\mu$ for $X_\mu \in \{B_\mu, Z'_\mu\}$, and the last term describes kinetic mixing between $Z'_\mu$ and the SM hypercharge gauge boson $B_\mu$, with mixing parameter $\epsilon \in [0, \pi/2)$. In this work, we leave the detailed form of the scalar potential $V(\Phi,S)$ unspecified and assume that its finite-temperature effective potential supports a FOPT from a $U(1)'$-symmetric phase to a broken phase. For example, the potential may contain $V \supset \tfrac{1}{2} m_S^2 S^2 + \mu S |\Phi|^2$, with $m_S$ the mass of $S$ and $\mu$ the portal coupling.

Before the FOPT, the vacuum expectation value (VEV) of $\Phi$ is $\langle\Phi\rangle = 0$. The singlet $S$ can still have a nonzero VEV in this phase, since at nonzero temperatures the portal term $\mu S|\Phi|^2$ acts as a tadpole term: thermal fluctuations give $\langle|\Phi|^2\rangle \simeq T^2 / 12$, which shifts $\langle S \rangle \simeq -\mu T^2 / (12 m_S^2)$.
We absorb this shift into the DM mass by defining $m_\chi^0$ to be the DM mass in the symmetric phase.
After the FOPT, we write $\Phi = (v_\Phi + \phi)/\sqrt{2}$ in unitary gauge, and $S$ acquires a change in VEV of $v_S$. The Yukawa term then contributes an additional DM mass,
\begin{equation}
    \label{eq:post-FOPT_DM_mass}
    \mathcal{L} \supset - m_\chi \overline{\chi} \chi \, ,
    \qquad
    m_\chi \equiv m_\chi^0 + y\, v_S \, ,
\end{equation}
so that $m_\chi$ is the DM mass after $U(1)'$ symmetry breaking. The sign of $y\, v_S$ determines whether the mass increases or decreases. The kinetic term of $\Phi$ provides $Z'$ with a mass of $m_{Z'} = g' Q'_\Phi v_\Phi$ at tree level.\footnote{
In the example potential $V \supset \tfrac12 m_S^2 S^2 + \mu S|\Phi|^2$, the tree-level minimum gives $v_S = -\mu v_\Phi^2/(2m_S^2)$, so the DM and $Z'$ masses are not independent:
\begin{equation*}
    \frac{-y\mu}{(Q'_\Phi m_S)^2} = \frac{2\,(m_\chi - m_\chi^0)\,{g'}^2}{m_{Z'}^2} \, .
\end{equation*}
Our analysis does not assume this model, so we treat $m_\chi^0$, $m_\chi$, and $m_{Z'}$ as free parameters. A concrete realization, however, has fixed $y$, $\mu$, $m_S$, $Q'_\Phi$, and $g'$, and so only the contour of the $m_\chi^0$--$m_\chi$ plane satisfying this relation for the chosen $m_{Z'}$ is consistent.
}

Therefore, the FOPT changes the masses of both the DM and $Z'$, and these changes can modify the annihilation cross section through the available phase space, including the opening or closing of annihilation channels. We take $\chi$ to be lighter than both $Z'$ and $\Phi$ after the FOPT, and we fix the post-FOPT $Z'$ mass in Sec.~\ref{sec:yield_conservation}. DM can then annihilate to SM particles only through $Z'$ exchange. The resulting cross section is suppressed by $m_{Z'}$ and the kinetic mixing parameter, and easily satisfies the limits from indirect-detection experiments. A suppressed present-day annihilation cross section therefore need not imply DM overproduction, since the relic abundance is set by the history described above.

\section{Relic Abundance Through a Late Phase Transition}
\label{sec:relic_abundance}
In the standard picture of thermal freeze-out for cold relics~\cite{Jungman:1995df,Bertone:2004pz,Hooper:2009zm,Olive:2003iq}, the number density of a particle species in the early Universe is described by a Maxwell--Boltzmann distribution due to thermal interactions maintaining equilibrium. As the Universe expands, populations become too sparse for particles to efficiently interact and number-changing processes effectively cease, thereby ``freezing out'' the particle abundance. Such a relic abundance for cold DM $\Omega_\mathrm{DM}$, defined as the fraction of the Universe's energy in DM today, is naturally diminished for higher rates of particle annihilation:
\begin{equation}
    \label{eq:relic_abundance}
    \Omega_\mathrm{DM} h^2 \approx \frac{m_\chi s_\mathrm{today} Y_\mathrm{fo}}{\rho_{c, \mathrm{today}} / h^2} \propto \frac{m_\chi}{T_\mathrm{fo} \sv} \,.
\end{equation}
Here, $s_\mathrm{today} = 2.74\times 10^{-38} \, \mathrm{GeV}^3$ is today's entropy density and $\rho_{c, \mathrm{today}} / h^2 = 8.18\times 10^{-47} \, \mathrm{GeV}^4$ gives today's critical energy density.
$h$ captures uncertainty in the present-day Hubble parameter $H_\mathrm{today} = 100 \, h \, \mathrm{km} \, \mathrm{s}^{-1} \, \mathrm{Mpc}^{-1}$.
The \textit{yield} $Y_\mathrm{fo} = n_\mathrm{fo}/s_\mathrm{fo}$ gives the ratio between the number density of DM particles and the entropy density at $T_\mathrm{fo}$.
$\sv$ denotes a thermal averaging of the product between the DM annihilation cross section $\sigma$ and the relative speed $v$ between annihilating DM particles.

For Dirac DM particles with masses of about 10~GeV and above, annihilation cross sections near~\cite{Steigman:2012nb}
\begin{equation}
    \label{eq:thermal_relic_cross_section}
    \sv_\mathrm{relic} \approx 4 \times 10^{-26} \, \text{cm}^3 / \text{s} = 3 \times 10^{-9} \, \text{GeV}^{-2}
\end{equation}
are required to match the observed relic abundance in today's epoch $\Omega_\mathrm{DM} h^2 = 0.1200 \pm 0.0012$~\cite{Planck:2018vyg}, assuming $s$-wave scattering dominates. This is the value used in this work.
This same $\sv_\mathrm{relic}$ would be required for DM described by complex scalar fields. If instead described by Majorana or real scalar fields, the DM is its own antiparticle, which halves the required $\sv_\mathrm{relic}$.

\subsection{Freeze-out Before the Phase Transition}
\label{sec:freeze-out}
Before the phase transition, the Universe is in the symmetric phase, and $Z^\prime$s are massless. The dominant annihilation channel in the symmetric phase is $\overline{\chi} \chi \rightarrow Z' Z'$. Other possible channels in the toy model Eq.~\eqref{eq:Lagrangian} include $\overline{\chi} \chi \rightarrow S S$ and $\overline{\chi} \chi \rightarrow \bar{f} f$ at tree level, with SM fermions $f$. The former channel is velocity-suppressed with a vanishing $s$-wave scattering cross section, while the latter is suppressed by small kinetic mixing.

As a proxy for thermal averaging, we simply take nonrelativistic limits of annihilation cross sections and expand $\sigma v$ as a power series in $v$.
For $\overline{\chi} \chi \rightarrow Z' Z'$ in our toy model,
\begin{equation}
\label{eq:DM_ZZ_sigmav}
    \sv^0 = \frac{(g' Q'_\chi)^4}{16\pi {m^0_\chi}^2} + \mathcal{O}(v^2) \,,    
\end{equation}
where the proportionality to $v^2$ depends on the chiral nature (vector vs. axial) of the coupling to $Z'$. This calculation agrees with standard $s$-wave ($v=0$) results~\cite{Pospelov:2007mp,Cline:2017tka}.\footnote{
Sommerfeld enhancement is expected to be negligible for the weaker gauge couplings considered in our benchmarks~\cite{Cassel:2009wt, Petraki:2015hla, Cirelli:2016rnw}. 
}

For complex scalar DM, the $t$-, $u$-, and four-point diagrams double the $s$-wave rate to $(g'Q'_\chi)^4/(8\pi {m_\chi^0}^2)$ (Eq.~(4) of Ref.~\cite{Su:2025mxv}).
Self-conjugate DM (Majorana fermions or real scalars) would require $Q'_\chi = 0$ to maintain gauge invariance in our particular toy model, meaning annihilation would be dominated by a different channel. Majorana DM can arise after the FOPT, as in Appendix~\ref{app:Toy}.

\subsection{Conservation of Yield}
\label{sec:yield_conservation}
Assuming the FOPT following freeze-out does not significantly change the number of particles or the entropy (entropy injection is included in Sec.~\ref{sec:DM_annihilation}), the yield is conserved and we can use Eq.~\eqref{eq:relic_abundance} to relate the pre- and post-FOPT masses and cross sections as
\begin{equation}
    \label{eq:yield_conservation}
    m_\chi^0 \sv^0 = m_\chi \sv \, ,
\end{equation}
where $0$ superscripts will denote pre-FOPT properties, and $m_\chi$ and $\sv$ are DM properties after the phase transition.

Yield conservation also requires that annihilation be negligible after the FOPT, when the $Z'$ is massive. The channel $\overline{\chi}\chi \to Z'Z'$ that set the pre-FOPT abundance remains open only if $m_{Z'} < m_\chi$. For $m_{Z'} \ll m_\chi$ its cross section would scale as $m_\chi^{-2}$, so that $\sv_{Z'Z'} \simeq \sv^0 (m_\chi^0/m_\chi)^2 = \sv_\mathrm{relic}\, m_\chi^0/m_\chi$ by Eq.~\eqref{eq:yield_conservation}. This is thermal-sized annihilation after the FOPT, which would alter the yield and is probed today by indirect detection. We therefore take
\begin{equation}
    m_{Z'} = 1.5\, m_\chi \, ,
\end{equation}
which closes this channel and leaves only $\overline{\chi}\chi \to \overline{f}f$ through kinetic mixing. Since this scales as $\epsilon^2$, it is largest at the upper bound $\epsilon_\mathrm{DD}$ of Sec.~\ref{sec:direct_detection}, where we find it far below the thermal-relic value and CMB limits for our benchmarks (Sec.~\ref{sec:benchmarks}).

\subsection{Abundance Dilution from Reheating and Entropy Injection}
\label{sec:DM_annihilation}
As a FOPT proceeds, its stored vacuum energy is released into the radiation bath, ``reheating'' the environment from some temperature $T$ to
\begin{equation}
    \label{eq:reheating_temperature}
    T_\mathrm{reh} = (1 + \alpha)^{1/4} T \, ,
\end{equation}
where $\alpha$ gives the ratio of vacuum energy to radiation energy~\cite{Leitao:2015fmj}.
With entropy density $s(T) \propto T^3$ in radiation (neglecting changes in degrees of freedom), this injection of entropy leads to a dilution of the DM yield after the FOPT, and hence a dilution of the relic abundance:
\begin{equation}
    \label{eq:reheating_dilution}
    \Omega_\mathrm{DM} \propto (1 + \alpha)^{-3/4} \, .
\end{equation}

We therefore consider two varieties of FOPTs, one weak and one strong. The weaker phase transition maintains $\alpha \ll 1$, and thus negligible DM dilution from reheating. The stronger, supercooled FOPT significantly dilutes the DM relic abundance, and we choose $\alpha = 10$ because the expected GW signal begins to saturate in strength beyond this point.

\begin{figure*}[t]
    \centering
    \includegraphics[width=\textwidth]{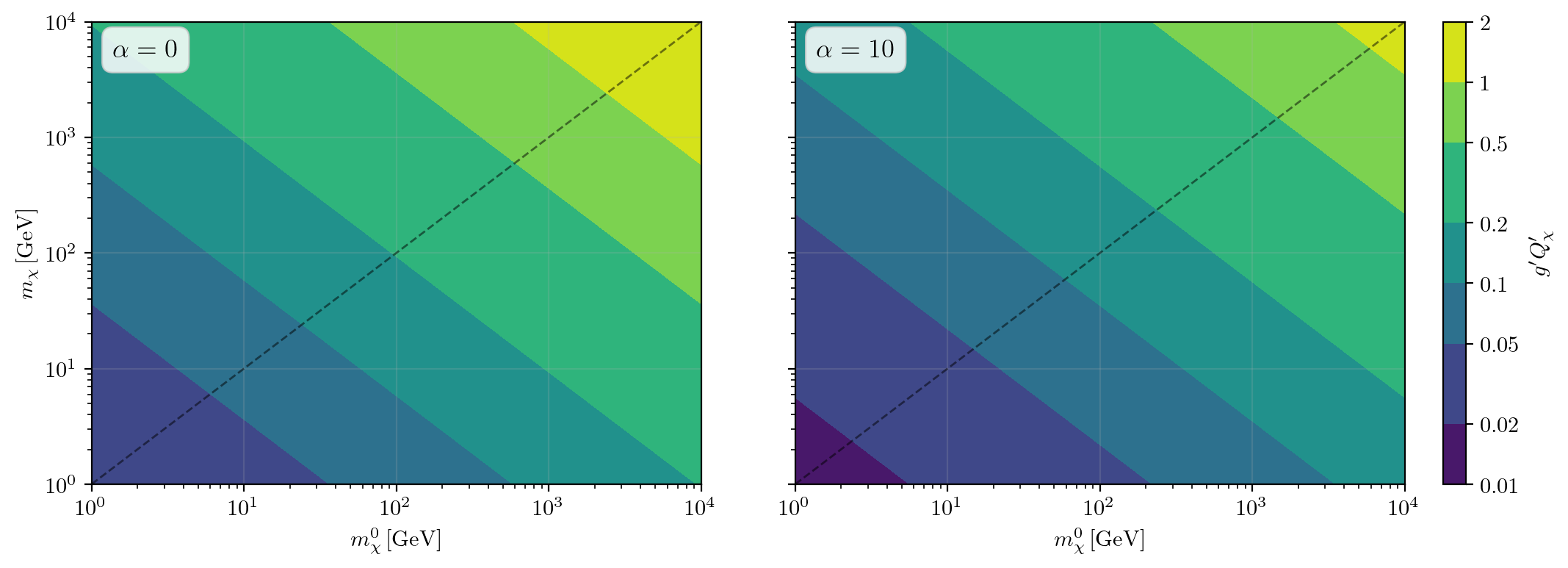}
    \caption{Dark gauge coupling $g'Q'_\chi$ required to reproduce the observed relic abundance [Eq.~\eqref{eq:coupling}] as a function of the DM masses before ($m_\chi^0$) and after ($m_\chi$) the FOPT, for negligible dilution from reheating ($\alpha = 0$, left) and $\alpha = 10$ (right). Above (below) the dashed diagonal at $m_\chi = m_\chi^0$, the FOPT increases (decreases) the DM mass.}
    \label{fig:gauge_couplings}
\end{figure*}

Combining Eqs. \eqref{eq:yield_conservation} and \eqref{eq:reheating_dilution}, the observed relic abundance requires a pre-FOPT annihilation cross section
\begin{equation}
  \langle\sigma v\rangle^0 = \langle\sigma v\rangle_{\rm relic}\,
  \frac{m_\chi}{m_\chi^0}\,(1+\alpha)^{-3/4} ,
  \label{eq:sigmav0}
\end{equation}
and, with Eq.~(\ref{eq:DM_ZZ_sigmav}), a dark coupling
\begin{equation}
  g'Q'_\chi = \left[16\pi\,\langle\sigma v\rangle_{\rm relic}\,
  m_\chi^0\, m_\chi\right]^{1/4} (1+\alpha)^{-3/16} .
  \label{eq:coupling}
\end{equation}
This coupling is shown in Fig.~\ref{fig:gauge_couplings} for negligible dilution ($\alpha = 0$) and for significant dilution ($\alpha = 10$).

At fixed $\alpha$, the coupling increases with either mass, and contours of constant coupling follow $m_\chi^0m_\chi=\mathrm{constant}$. The dashed diagonal marks $m_\chi=m_\chi^0$, separating transitions that increase the DM mass above the line from those that decrease it below. A mass increase raises the relic energy density and therefore requires more efficient annihilation before the transition, while a mass decrease has the opposite effect. Entropy injection lowers the final abundance, allowing a larger freeze-out yield and therefore a smaller annihilation cross section. Consequently, at fixed masses, the required coupling for $\alpha=10$ is approximately 0.64 times that in the negligible dilution limit.

\section{Constraints on Phase Transition Temperature}
\label{sec:PT_temperature}

Up to this point, the only imposition on the timing of the FOPT is that it must take place at temperatures $T_\mathrm{PT}$ well below freeze-out $T_\mathrm{fo}$.\footnote{
$T_\mathrm{PT}$ denotes the temperature at which the FOPT percolates, i.e.\ when expanding bubbles first form a connected network, which is a standard reference point for GW production~\cite{Athron:2023xlk}.
}
However, a change in DM mass may encourage its thermal production, inducing a second freeze-out period. This is especially important for models seeing a decrease in DM mass. To see why, consider the Boltzmann equation
\begin{equation}
    \label{eq:Boltzmann_equation}
    \diff{n}{t} = - 3 H n + \sv (n_\mathrm{eq}^2 - n^2) \, ,
\end{equation}
describing the change in number density $n$ of DM particles due to cosmic expansion with Hubble parameter $H$, thermal production, and annihilation. Cosmic expansion ($-3Hn$) and annihilation ($-\sv n^2$) deplete the abundance. Thermal production ($+\sv n_\mathrm{eq}^2$) increases abundance at a rate monotonic in $n_\mathrm{eq}$, which is the thermal equilibrium density described by a Maxwell--Boltzmann distribution:
\begin{align}
    n_\mathrm{eq}(T) &= \int \mathrm{d}^3 p \frac{g_\chi}{(2\pi)^3} \mathrm{e}^{-\sqrt{m_\chi^2 + |\mathbf{p}|^2} / T} \notag \\
    &= \frac{g_\chi}{2\pi^2} \, m_\chi^2 T \, K_2 \left(\frac{m_\chi}{T} \right) \,.
    \label{eq:equilibrium_distribution}
\end{align}
Internal degrees of freedom are given by $g_\chi$, which we take to be $g_\chi = 4$
for Dirac DM (Majorana and complex scalar DM have $g_\chi = 2$, and a real scalar has $g_\chi = 1$), and $K_2$ is the second-order modified Bessel function of the second kind.

For the cold relics considered here, with $T_\mathrm{fo} \approx m_\chi^0 / 25$, the DM is nonrelativistic at freeze-out with a thermal equilibrium density
\begin{equation}
    \label{eq:thermal_equilibrium_number_density}
    n_\mathrm{eq}(T) \approx g_\chi \left( \frac{m_\chi T}{2\pi}\right)^{3/2} \mathrm{e}^{-m_\chi / T} \, .
\end{equation}
Therefore, FOPTs with $m_\chi^0 > m_\chi$ will find increases in $n_\mathrm{eq}$; if significant, the greater thermal production may generate additional freeze out. To avoid such considerations, we ensure the FOPTs take place below the temperature at which thermal production would have been significant.

\begin{figure*}[t]
    \centering
    \includegraphics[width=\textwidth]{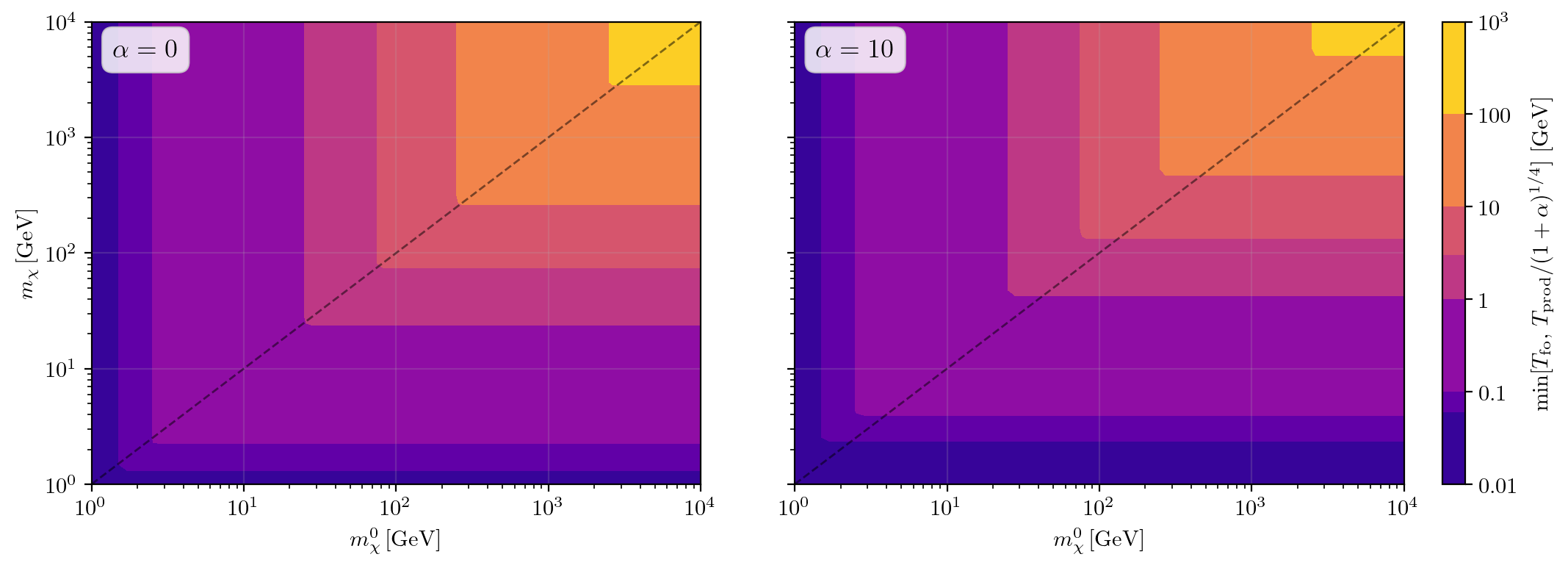}
    \caption{Upper bound on the FOPT temperature, $T_\mathrm{PT} \lesssim \min[T_\mathrm{fo}, T_\mathrm{prod}/(1+\alpha)^{1/4}]$ [Eq.~\eqref{eq:PT_temperature_bounds}], as a function of the DM masses before ($m_\chi^0$) and after ($m_\chi$) the FOPT, for $\alpha = 0$ (left) and $\alpha = 10$ (right). Vertical boundaries are set by freeze-out, $T_\mathrm{fo} \approx m_\chi^0/25$, and horizontal boundaries by the requirement that DM not be thermally produced after the transition. The dashed diagonal marks $m_\chi = m_\chi^0$.}
    \label{fig:PT_temperatures}
\end{figure*}

This temperature, denoted $T_\mathrm{prod}$, will be defined through
\begin{equation}
    \label{eq:thermal_production_temperature}
    3 H(T_\mathrm{prod}) n(T_\mathrm{prod}) = \sv n_\mathrm{eq}(T_\mathrm{prod})^2 \, ,
\end{equation}
when thermal production is comparable to the abundance dilution from cosmic expansion.
Here $\sv$ is the post-FOPT annihilation cross section. Rather than computing it from a specific portal to the SM, we take the value required by a thermal relic of mass $m_\chi$ to reproduce the observed abundance (after any dilution). Eqs.~\eqref{eq:yield_conservation} and \eqref{eq:reheating_dilution} give
$\sv = (1+\alpha)^{-3/4}\, \sv_\mathrm{relic}$.
We assume a Universe dominated by radiation so that
\begin{equation}
    \label{eq:Hubble_parameter}
    H(T)^2 = \frac{8\pi G}{3} \rho(T) \,,
    \quad
    \rho(T) = \frac{\pi^2}{30} g_*(T) T^4
\end{equation}
with gravitational constant $G=6.709\times 10^{-39} \, \mathrm{GeV}^{-2}$ and $g_*(T)$ providing the number of degrees of freedom in radiation at temperature $T$, whose SM contributions are found in Ref.~\cite{Borsanyi:2016ksw}.
Employing our assumption of constant yield, $n(T) = Y_\mathrm{DM}\, s(T)$ is used to solve Eq.~\eqref{eq:thermal_production_temperature}, where $Y_\mathrm{DM}$ is the post-FOPT yield fixed by the observed relic abundance, i.e. the freeze-out yield diluted by $(1+\alpha)^{-3/4}$, with
\begin{equation}
    \label{eq:entropy_density}
    s(T) = \frac{2\pi^2}{45} g_{*s}(T) T^3 \, 
\end{equation}
and entropy degrees of freedom $g_{*s}$ again found in Ref.~\cite{Borsanyi:2016ksw}. In sum, we demand
\begin{equation}
    \label{eq:PT_temperature_bounds}
    T_\mathrm{PT} \lesssim \min[T_\mathrm{fo}, T_\mathrm{prod} / (1+\alpha)^{1/4}] \, ,
\end{equation}
as given in Fig.~\ref{fig:PT_temperatures}.

\section{Constraints on Kinetic Mixing}
\label{sec:kinetic_mixing_constraints}

Kinetic mixing is the only coupling we include between the dark sector and the SM, and it is bounded from both sides.
We denote by $\epsilon_\mathrm{eq}$ an estimate of the smallest mixing that keeps the dark sector in thermal contact with the SM until freeze-out, which depends on the pre-FOPT DM mass. Further, $\epsilon_\mathrm{DD}$ denotes the largest mixing not excluded by current direct-detection experiments, which depends on the post-FOPT masses.
Viable mixings satisfy $\sin(\epsilon_\mathrm{eq}) < \sin(\epsilon) < \sin(\epsilon_\mathrm{DD})$, and we estimate each bound below.

\subsection{Kinetic Mixing and $Z$--$Z'$ Mixing}
\label{sec:kinetic_mixing}
The kinetic mixing term in Eq.~\eqref{eq:Lagrangian} is removed by the field redefinition $B_\mu \to \hat{B}_\mu - \tan(\epsilon) \,\hat{Z}'_\mu$, $Z'_\mu \to \hat{Z}'_\mu/\cos(\epsilon)$.
After electroweak symmetry breaking, this induces a mass mixing between $Z'$ and the SM $Z$ boson of mass $m_Z = 91.19$~GeV.
Diagonalizing the mixing, by a rotation through the $Z$--$Z'$ mixing angle $\xi$, yields the physical mass eigenstates, which we again denote $Z$ and $Z'$ ($Z_1$ and $Z_2$ in Appendix~\ref{app:kinetic_mixing}).
Throughout, $m_{Z'}$ denotes the physical $Z'$ mass, which differs from $g'Q'_\Phi v_\Phi$ only
at $\mathcal{O}(\epsilon^2)$.

We assume SM fermions $f$ carry no $U(1)'$ charge, so their couplings to $Z'$ arise entirely from mixing.
Defining the coupling $g^f_{Z'}$ of each chirality of a SM fermion $f$ through $D_\mu \supset -\ii g^f_{Z'} Z'_\mu$, these couplings are, for $\epsilon \ll 1$ and in the two limits relevant here,
\begin{align}
    \label{eq:Zprime_couplings}
    g^{f}_{Z'} &\simeq -\epsilon\, g_Y Y_f \,, & m_{Z'} &\gg m_Z \,, \\
    g^{f}_{Z'} &\simeq -\epsilon\, c_W\, e\, Q_f \,, & m_{Z'} &\ll m_Z \,.
\end{align}
Here $e$ is the electromagnetic coupling and $g_Y$ the SM hypercharge coupling, related by $e = g_Y c_W$ with $c_W = \cos(\theta_W)$ and $\theta_W$ the weak mixing angle.
$Q_f$ is the electric charge of $f$ in units of $e$, and $Y_f = Q_f - T_{3,f}$ is its hypercharge, with $T_{3,f}$ its weak isospin.
The $Z'$ thus couples to the hypercharge current when heavy, and behaves as a dark photon when light. Before the FOPT the $Z'$ is massless and couples to SM fermions as in the second line of Eq.~\eqref{eq:Zprime_couplings}, while after the FOPT we use the full expressions of Appendix~\ref{app:kinetic_mixing}.

\subsection{Lower Bound on Kinetic Mixing: Thermal Equilibrium}
\label{sec:thermal_equilibrium}

Before the FOPT, the dark sector must be in thermal contact with the SM through the kinetic-mixing portal, as assumed in the freeze-out calculation above.
We estimate whether the portal is strong enough by requiring that the SM bath can populate $\chi$ up to its equilibrium density $n_{\chi,\mathrm{eq}}$ at the SM temperature.
If $n_\chi \ll n_{\chi,\mathrm{eq}}$, the Boltzmann equation is dominated by the production term $\sv_{\overline\chi\chi\to\overline{f}f}\, n_{\chi,\mathrm{eq}}^2$, where $\sv_{\overline\chi\chi\to\overline{f}f}$ is the cross section for annihilation into SM fermions $f$ through a massless $Z'$.
Production brings $n_\chi$ to $n_{\chi,\mathrm{eq}}$ within a time $(n_{\chi,\mathrm{eq}}\sv_{\overline\chi\chi\to\overline{f}f})^{-1}$, so we require
\begin{align}
    \Gamma_{\rm eq} \equiv n_{\chi,\mathrm{eq}}\, \sv_{\overline\chi\chi\to\overline{f}f} \gtrsim H \, , \\
    n_{\chi,\mathrm{eq}}(T) = \frac{(m_\chi^0)^2\, T}{\pi^2}\, K_2\!\left(\frac{m_\chi^0}{T}\right), \notag
\end{align}
where $K_2$ is a modified Bessel function and $n_{\chi,\mathrm{eq}}$ counts $\chi$ alone (two spin states).

The ratio $\Gamma_{\rm eq}/H$ is largest for $T\sim m_\chi^0$, but there $\chi$ is no longer nonrelativistic and the $v=0$ cross section below does not apply. We therefore evaluate the condition at $T_\mathrm{eq} \equiv m_\chi^0/x_\mathrm{eq}$ with $x_\mathrm{eq}=3$ and check the result against the full thermal average at $T=m_\chi^0$ (see below).
Using $H(T)$ from Eq.~\eqref{eq:Hubble_parameter}, the condition $\Gamma_{\rm eq} \gtrsim H$ becomes
\begin{equation}
    \label{eq:sv_eq}
    \sv_{\overline\chi\chi\to\overline{f}f} \gtrsim \sv_\mathrm{eq} \equiv
    \frac{\pi^2}{x_\mathrm{eq}\,K_2(x_\mathrm{eq})}
    \sqrt{\frac{8\pi^3 g_*}{90}}\;\frac{\sqrt{G}}{m_\chi^0} \, ,
\end{equation}
with $g_*$ evaluated at $T_\mathrm{eq}$.

Since $T_\mathrm{eq} = m_\chi^0/3 \lesssim T_\mathrm{EW} \simeq 160$~GeV~\cite{DOnofrio:2015gop} in all our benchmarks, electroweak symmetry is broken at $T_\mathrm{eq}$ and the massless $Z'$ couples to SM fermions through $g^f_{Z'} = -\epsilon\, c_W\, e\, Q_f$ (Eq.~\eqref{eq:Zprime_couplings}). For $2 m_\chi^0 \gtrsim m_Z$ we neglect $Z$ exchange, which would shift this coupling toward the hypercharge current and change $\sv$ by $\lesssim 10\%$. For $m_\chi^0 \gtrsim 3\,T_\mathrm{EW} \simeq 480$~GeV the SM is in its symmetric phase at $T_\mathrm{eq}$ and Eq.~\eqref{eq:sigma_v_ff} does not apply.

For $\epsilon \ll 1$ the tree-level $s$-wave annihilation for Dirac DM is quantified by
\begin{align}
\label{eq:sigma_v_ff}
    \sv_{\overline\chi\chi\to\overline{f}f}
    &= \frac{g'^2 Q_\chi'^2\, \epsilon^2\, c_W^2\, e^2}{16\pi\, (m_\chi^0)^2} \notag \\
    &\quad \times \sum_f N_f Q_f^2
    \left(1 + \frac{m_f^2}{2 (m_\chi^0)^2}\right)
    \sqrt{1 - \frac{m_f^2}{(m_\chi^0)^2}} \, ,
\end{align}
where the sum runs over SM fermions with $m_f < m_\chi^0$, $m_f$ is the mass of $f$, and $N_f$ is its color multiplicity ($3$ for quarks, $1$ for leptons). We use this $v=0$ value at $T_\mathrm{eq}$ and neglect velocity corrections.
(Complex scalar annihilation is $p$-wave at leading order.)
Setting Eq.~\eqref{eq:sigma_v_ff} equal to $\sv_\mathrm{eq}$ defines our estimate of the equilibrium bound: $\epsilon_\mathrm{eq}$ is the smallest mixing for which the condition above is satisfied. For fixed $g' Q'_\chi$ it scales as
\begin{equation}
    \sin(\epsilon_\mathrm{eq}) \simeq \epsilon_\mathrm{eq}
    \propto \frac{1}{g' Q_\chi'} \sqrt{\frac{m_\chi^0}{G^{-1/2}}} \, ,
\end{equation}
where $x_\mathrm{eq}$ is held fixed and the slow dependence on $g_*$ is neglected.

This criterion is only a rough estimate: it uses a single temperature and the $v=0$ cross section, and it does not follow the dark-sector temperature between $T_\mathrm{eq}$ and $T_\mathrm{fo}$.
As a check, we repeated the estimate with the full thermal average~\cite{Gondolo:1990dk} of the exact tree-level cross section for $\overline{f}f \leftrightarrow \overline{\chi}\chi$, evaluated at $T = m_\chi^0$, where $\Gamma_{\rm eq}/H$ is largest.
For our benchmarks this changes $\epsilon_\mathrm{eq}$ by at most 5\%.

\subsection{Upper Bound on Kinetic Mixing: Direct Detection}
\label{sec:direct_detection}
Direct-detection experiments probe DM today, so throughout this subsection $m_\chi$ and $m_{Z'}$ are the post-FOPT masses.
The momentum transfer in a nuclear recoil of energy $E_R$ is $q = \sqrt{2 m_A E_R}$, where $m_A$ is the mass of the target nucleus; for $E_R \lesssim 100$~keV this gives $q \lesssim 0.2$~GeV for xenon, the heaviest target we consider.
This is below the mediator masses we consider, so tree-level $Z$ and $Z'$ exchange reduces to the contact interaction~\cite{Frandsen:2011cg}
\begin{equation}
    \mathcal{L}_\mathrm{eff} = -\sum_{N=p,n} f_N \, \left(\overline{\chi}\gamma^\mu\chi \right) \left(\overline{N}\gamma_\mu N\right) \, ,
\end{equation}
where $N$ is the proton $p$ or neutron $n$ and $f_N$ is the effective coupling to $N$ (Appendix~\ref{app:direct_detection}).

We assume no $Z$--$Z'$ mass mixing, i.e.\ no term $\delta m^2 Z_\mu Z'^\mu$ in the Lagrangian. Because $\Phi$ is a SM singlet, such a term could only arise from higher-dimensional operators, and would generate isospin violation, $f_n \neq 0$, and change the results below~\cite{Frandsen:2011cg}.
For kinetic mixing alone, the $Z'$ couples to quarks only through their electric charge, as a dark photon with effective mixing $\epsilon\, c_W$, for any $m_{Z'}$ (Appendix~\ref{app:direct_detection}):
\begin{equation}
    \label{eq:nucleon_couplings}
    f_p = -\frac{g' Q'_\chi\, e\, c_W \sin(\epsilon)}{\overline m_{Z'}^2} \, ,
    \qquad f_n = 0 \, ,
\end{equation}
where $\overline m_{Z'}$ is the Lagrangian $Z'$ mass of Appendix~\ref{app:kinetic_mixing}, equal to the physical mass $m_{Z'}$ up to $\mathcal{O}(\epsilon^2)$ corrections.

Experimental limits are quoted as a per-nucleon cross section $\sigma_\mathrm{SI}$ assuming equal couplings to protons and neutrons~\cite{MarrodanUndagoitia:2015veg}. For a target nucleus with $Z$ protons and $A$ nucleons, the equivalent cross section, using Eqs.~\eqref{eq:nucleon_couplings}, is
\begin{align}
    \label{eq:sigma_SI}
    \sigma_\mathrm{SI}
    &= \frac{\mu_{\chi N}^2}{\pi}\,
       \frac{\left[Z f_p + (A - Z) f_n\right]^2}{A^2}
       \notag \\
    &= \frac{\mu_{\chi N}^2}{\pi}
       \left(\frac{Z}{A}\right)^2
       \frac{\left[g' Q'_\chi\, e\, c_W \sin(\epsilon)\right]^2}{\overline m_{Z'}^4} \, ,
\end{align}
where $\mu_{\chi N} = m_\chi m_N/(m_\chi + m_N)$ is the DM--nucleon reduced mass, and $m_N \approx 0.94$~GeV is the nucleon mass.

For xenon (LZ, PandaX-4T, and XENONnT), $Z = 54$ and $A = 132$, and for argon (DarkSide-50), $Z = 18$ and $A = 40$, so only $(Z/A)^2 \approx 0.17$ and $0.20$, respectively, of the coherent enhancement survives because the neutrons do not couple.
We define $\sin(\epsilon_\mathrm{DD})$ as the largest $\sin(\epsilon)$ for which $\sigma_\mathrm{SI}$ lies below the experimental upper limit at the DM mass $m_\chi$.
We take at each mass the strictest of the spin-independent limits from LZ, using its 4.2 tonne-year search~\cite{LZ:2024zvo} for $m_\chi \geq 9$~GeV and its 5.7 tonne-year low-mass search~\cite{LZ:2025igz} for $3 \leq m_\chi \leq 9$~GeV; from the ionization-only light-DM searches of PandaX-4T~\cite{PandaX:2025rrz} and XENONnT~\cite{XENON:2026qow}; and from the DarkSide-50 search for the Migdal effect~\cite{DarkSide:2022dhx}.

DM--electron scattering is negligible. The $Z'$ couples to electrons with the same strength as to protons, so at the bound $\sigma_\mathrm{SI} = \sigma_\mathrm{lim}$ the electron cross section is $\sigma_e = (\mu_{\chi e}/\mu_{\chi N})^2 (A/Z)^2 \sigma_\mathrm{lim} \lesssim 4\times10^{-6}\,\sigma_\mathrm{lim}$, where $\mu_{\chi e}$ is the DM--electron reduced mass.
In the range we consider, this is many orders of magnitude below current electron-recoil limits~\cite{XENON:2026qow}.

Real scalar or Majorana DM has no vector current, so spin-independent scattering is velocity suppressed, and spin-dependent scattering also vanishes at zero momentum transfer for kinetic mixing alone (Appendix~\ref{app:direct_detection}). Complex scalar DM has the same vector coupling and the same cross section as the Dirac case.
We assume no coupling of the SM Higgs to $\Phi$ or $S$, so they mediate no tree-level scattering.

Direct detection bounds $m_{Z'}$ from below, but only weakly, so it does not constrain the choice $m_{Z'} = 1.5\, m_\chi$ made here.
The least constrained mixing is $\epsilon_\mathrm{eq}$, where $\sv_{\overline\chi\chi\to\overline{f}f} = \sv_\mathrm{eq}$ (Eq.~\eqref{eq:sv_eq}).
Since $\sigma_\mathrm{SI}$ and $\sv_{\overline\chi\chi\to\overline{f}f}$ both scale as $(g' Q'_\chi \epsilon)^2$, the coupling cancels, $\sigma_\mathrm{SI}(\epsilon_\mathrm{eq}) \sim \sv_\mathrm{eq}\,(\mu_{\chi N} m_\chi^0/m_{Z'}^2)^2$, and requiring $\sigma_\mathrm{SI}(\epsilon_\mathrm{eq}) < \sigma_\mathrm{lim}$ gives
\begin{equation}
    m_{Z'} \gtrsim \sqrt{\mu_{\chi N}\, m_\chi^0}\, \left( \sv_\mathrm{eq}/\sigma_\mathrm{lim} \right)^{1/4} \, .
\end{equation}
This is of order the geometric mean of the nucleon and DM masses, far below $m_\chi$ for heavy DM, and varies only as the fourth root of $\sigma_\mathrm{lim}$, so it is insensitive to further improvements in direct detection.

For $m_{Z'} = 1.5\, m_\chi$ this condition is satisfied, so $\epsilon_\mathrm{eq} < \epsilon_\mathrm{DD}$ at every point of the $m_\chi^0$--$m_\chi$ plane where the equilibrium bound applies ($m_\chi^0 \lesssim 3\, T_{\rm EW} \simeq 480$~GeV; Sec.~\ref{sec:thermal_equilibrium}). We verified this numerically over $1~\mathrm{GeV} \leq m_\chi, m_\chi^0 \leq 10^4$~GeV. Since $g' Q'_\chi$ cancels in the ratio $\epsilon_\mathrm{eq}/\epsilon_\mathrm{DD}$, this holds for any dilution $\alpha$, within the perturbative range of $g'$.

Collider searches provide additional constraints on the kinetic mixing. For the mass relation $m_{Z'}=1.5 m_\chi$ used in this work, the decay $Z'\to\chi\bar\chi$ is kinematically forbidden. The relevant collider constraints come from radiative production for lighter $Z^{\prime}$~\cite{ATLAS:2024uvu,BaBar:2014zli}, and resonant-dilepton searches for heavier $Z^{\prime}$~\cite{CMS:2021ctt,ATLAS:2026nqc}. For all benchmarks in Table~\ref{tab:GW_benchmarks}, the resulting collider bounds are weaker than the direct-detection bound $\sin(\epsilon_{\rm DD})$. Across the $m_\chi^0$--$m_\chi$ plane, collider searches provide a stronger upper bound on $\epsilon$ for DM masses of a few GeV, where direct-detection experiments lose sensitivity. For $m_\chi$ around a TeV, the collider and direct detection bounds can be comparable, as the increasing $Z'$ mass suppresses the direct detection cross section rapidly, while the mediator can still be produced on shell at the LHC. In both regions, $\sin(\epsilon_{\rm eq})$ lies well below the collider bounds, so a viable window for the kinetic mixing remains throughout.

\section{Benchmark Models and Gravitational Waves}
\label{sec:benchmarks}
We now combine the preceding constraints into benchmark models and compute their gravitational-wave (GW) signals. A benchmark is specified in two steps. First, the FOPT is characterized by its strength $\alpha$, inverse duration $\beta/H$, bubble wall speed $v_w$, and temperature $T_\mathrm{PT}$, which together determine the GW spectrum. Throughout we take $v_w = 1$ and compute spectra with the fits of Ref.~\cite{Allahverdi:2024ofe}, using the reheating temperature of Eq.~\eqref{eq:reheating_temperature}, which follows from $T_\mathrm{PT}$ and $\alpha$.
Second, the DM sector must be compatible with this choice. Of the four GW parameters, only $\alpha$ and $T_\mathrm{PT}$ enter the DM analysis, through the dilution of the relic abundance in Eq.~\eqref{eq:reheating_dilution} and the bound of Eq.~\eqref{eq:PT_temperature_bounds}. That bound does not fix the masses uniquely: it requires $m_\chi^0 \gtrsim 25\, T_\mathrm{PT}$ and a post-FOPT mass large enough that $T_\mathrm{prod}/(1+\alpha)^{1/4} \geq T_\mathrm{PT}$ (Fig.~\ref{fig:PT_temperatures}), leaving a region of allowed $(m_\chi^0, m_\chi)$. Once a point in this region is chosen, the coupling $g'Q'_\chi$ is set by the relic abundance (Fig.~\ref{fig:gauge_couplings}), and the kinetic mixing is confined to the window $\epsilon_\mathrm{eq} < \epsilon < \epsilon_\mathrm{DD}$ set by thermal equilibrium and direct detection (Sec.~\ref{sec:direct_detection}).

\subsection{Benchmarks}
Table~\ref{tab:GW_benchmarks} lists three benchmarks, each chosen with a different motivation. BM1 is found to fit the pulsar timing array data of NANOGrav~\cite{NANOGrav:2023gor,NANOGrav:2023hde,NANOGrav2026KDE}. BM2 could be simultaneously probed by LISA~\cite{Caprini:2019egz,Robson:2018ifk} and THEIA~\cite{Garcia-Bellido:2021zgu}, while maintaining $m_\chi > 200$~GeV, as suggested by the possible LZ event~\cite{LZ:2026axp}. BM3 produces a minimal signal within reach of LISA. For each, the table gives the GW parameters, the DM masses before and after the FOPT, the required coupling $g'Q'_\chi$, and the allowed range of kinetic mixing.
Even at $\epsilon = \epsilon_\mathrm{DD}$, the present-day annihilation $\overline{\chi}\chi \to \overline{f}f$ of all benchmarks is found to be safely below the \emph{Planck} CMB limits~\cite{Slatyer:2015jla}.

\begin{table}
    \centering
    \begin{tabular}{l c c c}
    \hline \hline
     & BM1 & BM2 & BM3 \\
     \hline
     $\alpha$ & 10 & 10 & 10 \\
     $\beta/H$ & 7 & 40 & 4000 \\
     $v_w$ & 1 & 1 & 1 \\
     $T_\mathrm{PT}$ [GeV] & 0.06 & 10 & 3 \\
     \hline
     $m_\chi^0$ [GeV] & 1.5 & 300 & 75 \\
     $m_\chi$ [GeV] & 5 & 505 & 150 \\
     $g^\prime Q'_\chi$ & 0.0215 & 0.256 & 0.134 \\
     $\sin(\epsilon_\mathrm{eq})$ & $5.0\times10^{-6}$ & $5.3\times10^{-6}$ & $5.3\times10^{-6}$ \\
     $\sin(\epsilon_\mathrm{DD})$ & $1.8\times10^{-4}$ & $7.5\times10^{-3}$ & $7.1\times10^{-4}$ \\
     \hline \hline
    \end{tabular}
    \caption{Benchmarks. 
    The upper block lists the FOPT parameters: strength $\alpha$, inverse duration $\beta/H$, bubble wall speed $v_w$, and temperature $T_\mathrm{PT}$. The lower block lists the DM masses before ($m_\chi^0$) and after ($m_\chi$) the FOPT, the coupling $g'Q'_\chi$ for which freeze-out yields the observed relic abundance, and the bounds on the kinetic mixing $\epsilon$ from our thermal-equilibrium estimate ($\epsilon_\mathrm{eq}$) and direct detection ($\epsilon_\mathrm{DD}$), so that viable mixings satisfy $\sin(\epsilon_\mathrm{eq}) < \sin(\epsilon) < \sin(\epsilon_\mathrm{DD})$. All benchmarks take $m_{Z'} = 1.5\,m_\chi$.
    }
    \label{tab:GW_benchmarks}
\end{table}

\subsection{Gravitational-Wave Signals}
The GW signal of a benchmark is determined by the four FOPT parameters introduced above. Roughly, the strength $\alpha$ is the ratio of the vacuum energy released to the radiation energy density, and it sets the overall amplitude of the signal.
The inverse duration $\beta \equiv \left.\mathrm{d}\ln\Gamma/\mathrm{d}t\right|_{T_\mathrm{PT}}$,
where $\Gamma$ is the bubble nucleation rate per unit volume, so that
$\Gamma(t)\simeq\Gamma(t_\mathrm{PT})\,e^{\beta(t-t_\mathrm{PT})}$, enters through $\beta/H$, the inverse number of Hubble times a transition takes to complete. Larger $\beta/H$ moves the spectrum to higher frequencies and weakens it.
The temperature sets the overall frequency scale, since the spectrum is redshifted from the epoch after reheating, and the wall speed $v_w$ affects both how efficiently the released energy sources each GW component and where each component peaks. More precise definitions of $\alpha$ and $\beta$, including the choice of the temperature at which they are evaluated, are given in Ref.~\cite{Athron:2023xlk}, which also reviews GWs from FOPTs more generally. The DM analysis constrains only $\alpha$ and $T_\mathrm{PT}$, so we choose $\beta/H$ to place each signal in its target detector's band.

Three sources contribute to the signal: sound waves in the plasma~\cite{Hindmarsh:2013xza,Hindmarsh:2015qta,Hindmarsh:2017gnf}, collisions of bubble walls~\cite{Lewicki:2020jiv}, and magnetohydrodynamic turbulence~\cite{Caprini:2009yp}. We take the total spectrum to be their sum~\cite{Caprini:2015zlo} and use the numerical fits from Ref.~\cite{Allahverdi:2024ofe}, reproduced in Appendix~\ref{app:GW}. For further discussion of strongly supercooled transitions like the $\alpha = 10$ cases considered here, see Ref.~\cite{Ellis:2019oqb}. For simplicity we assume $v_w = 1$, a conservative fraction of the latent heat going into turbulence, and adiabatic, radiation-dominated expansion after reheating when redshifting to today. Since the fits are evaluated in the post-FOPT plasma, they use the reheating temperature $T_\mathrm{reh}$ of Eq.~\eqref{eq:reheating_temperature} rather than $T_\mathrm{PT}$, as is appropriate for redshifting the signal~\cite{Athron:2023xlk}.

\begin{figure}
    \centering
    \includegraphics[width=1.0\linewidth]{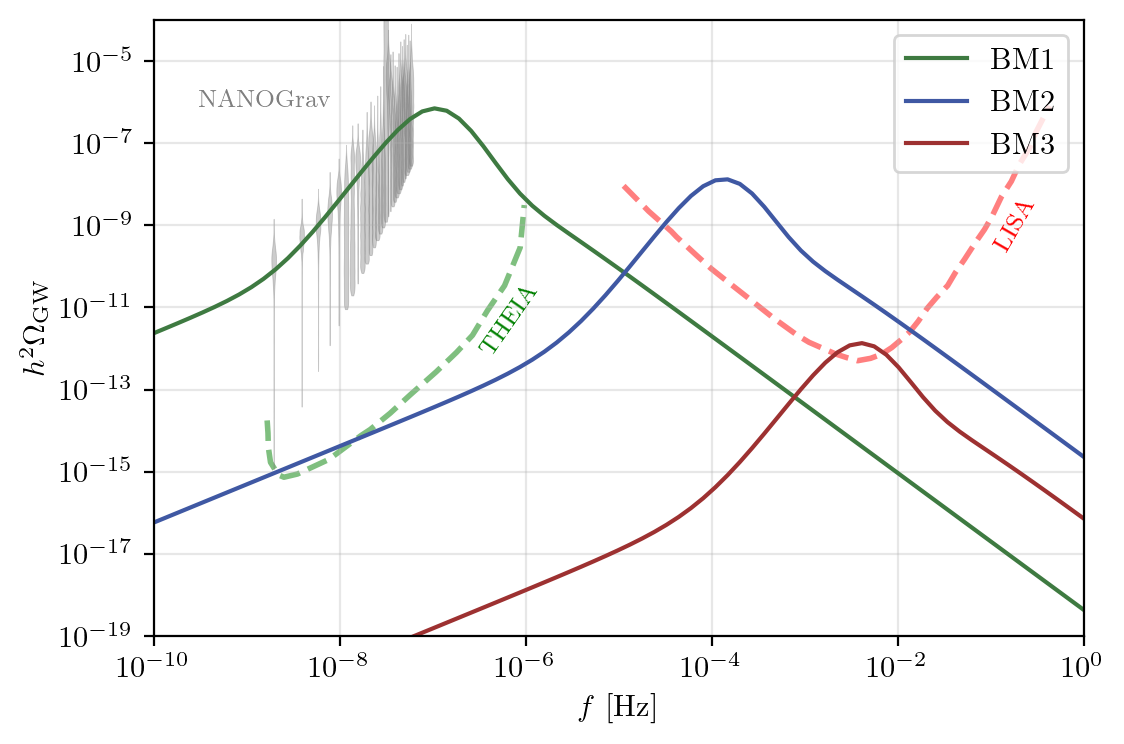}
    \caption{GW spectra $h^2\Omega_\mathrm{GW}$ as a function of present-day frequency $f$ for the benchmarks of Table~\ref{tab:GW_benchmarks}. The spectra are computed with the fits of Ref.~\cite{Allahverdi:2024ofe} for $v_w = 1$ and evaluated at the reheating temperature $T_\mathrm{reh}$. The shaded region shows the NANOGrav posterior~\cite{NANOGrav:2023gor,NANOGrav:2023hde,NANOGrav2026KDE}, and the dashed curves show the projected sensitivities of LISA~\cite{Caprini:2019egz,Robson:2018ifk} and THEIA~\cite{Garcia-Bellido:2021zgu}.}
    \label{fig:GW_benchmarks}
\end{figure}

A GW signal also constrains the DM masses within this mechanism. In the spectral fits of Appendix~\ref{app:GW}, the peak frequency scales as $(\beta/H)\,T_\mathrm{reh}$, while the peak amplitude depends on $\alpha$ and $\beta/H$ but not directly on $T_\mathrm{reh}$. For $\alpha \gtrsim 10$, where the amplitude saturates in $\alpha$, a measured spectrum therefore fixes $\beta/H$ through its amplitude, and then $T_\mathrm{reh}$ and $T_\mathrm{PT} = T_\mathrm{reh}/(1+\alpha)^{1/4}$ through its frequency. Since Eq.~\eqref{eq:PT_temperature_bounds} is an upper bound on $T_\mathrm{PT}$, this translates into lower bounds on the DM masses: $m_\chi^0 \gtrsim 25\,T_\mathrm{PT}$, and a post-FOPT mass above the threshold shown in Fig.~\ref{fig:PT_temperatures}. At fixed peak frequency $f$, $T_\mathrm{reh} \propto f/(\beta/H)$, so a stronger signal (smaller $\beta/H$) requires a higher $T_\mathrm{reh}$ and $T_\mathrm{PT}$, and hence heavier DM. Larger $\alpha$ lowers $T_\mathrm{PT}$ at fixed $T_\mathrm{reh}$, but only as $(1+\alpha)^{-1/4}$, so the lower bounds are controlled mainly by $\beta/H$.

\section{Conclusion}
\label{sec:conclusion}

We have proposed a mechanism that utilizes DM freeze-out in a standard radiation-dominated history and a FOPT in the dark sector that changes DM mass and cross section to yield the correct DM relic abundance.
While freeze-out fixes the number of DM particles per comoving volume, the observed relic abundance is set by the pre-FOPT annihilation cross section and the ratio of the DM masses before and after the transition, rather than by the present-day mass and cross section alone. This relaxes the tension between the thermal-relic cross section and the null results of indirect and direct searches for DM. GWs produced in the FOPT can provide a complementary observational signal of the scenario. We presented a toy model to illustrate an explicit realization of this mechanism in agreement with various experimental constraints.

Our main results concern calculations of the DM relic density and the accompanying GW signal from the FOPT. They are largely independent of details specific to a particle physics realization, and instead depend on a handful of parameters in the scenario: the phase transition temperature 
$T_\mathrm{PT}$ that is subject to the bound in Eq.~\eqref{eq:PT_temperature_bounds} to ensure that no DM is thermally produced after the FOPT,  
and the FOPT parameters $\alpha$, $\beta/H$, and $v_w$, which (together with $T_{\rm PT}$) fix the GW spectrum. As we showed, a measured GW spectrum yields lower bounds on the DM mass before the FOPT, $m_\chi^0 \gtrsim 25\,T_\mathrm{PT}$, and on its present-day value $m_\chi$ above the threshold of Fig.~\ref{fig:PT_temperatures}; both are controlled mainly by $\beta/H$.

Our secondary results involve limits from DM direct-detection searches and particle physics experiments. 
They merely concern constraints that an explicit particle physics realization must satisfy for the scenario to be successful. For example, in the toy model we considered, DM is a Dirac fermion, and direct-detection limits set tight bounds on the kinetic mixing parameter. These bounds can be significantly relaxed if the DM is a Majorana fermion after the FOPT (Appendix~\ref{app:Toy}), in which case vector current vanishes.

A natural next step is to build explicit particle physics models with fermionic or scalar DM to realize this mechanism. A dedicated study of the scalar potential of such a model would determine which values of the FOPT parameters $\alpha$, $\beta/H$, and $T_\mathrm{PT}$ (which we treated as free parameters) can arise. Moreover, one can use detection of a GW background in tandem with a signal from DM searches to test the scenario directly, since the former fixes $T_\mathrm{PT}$ and hence the DM mass floors derived above.

\section*{Acknowledgments}
The work of R.A. is supported in part by the National Science Foundation under grant number PHY-2609631.
The work of C.H. has been supported by the U.S.~Department of Energy under grant No.~DE-FG02-13ER41976/DE-SC0009913.
The work of P.H. is supported by the National Science Foundation under grant number PHY-2412875.
For facilitating portions of this research, the authors wish to acknowledge the Center for Theoretical Underground Physics and Related Areas (CETUP*), The Institute for Underground Science at Sanford Underground Research Facility (SURF), and the South Dakota Science and Technology Authority for hospitality and financial support, as well as for providing a stimulating environment.

\appendix
\section{Other Toy Models with Fermionic Dark Matter}
\label{app:Toy}
Here, we introduce other toy models with a fermionic DM candidate whose mass is affected by a FOPT. The first model includes a Dirac fermion $\chi$ and a complex scalar $\Phi$ with respective $U(1)^{\prime}$ charges $Q^{\prime}_\chi$ and $Q^{\prime}_\Phi$ under the dark $U(1)^{\prime}$ symmetry, where $Q^{\prime}_\Phi = - 2 Q^{\prime}_\chi$.  
Terms in the Lagrangian that are responsible for DM mass are
\begin{eqnarray}
\label{eq:Lagrangian2}
{\cal L} & \supset &  - m_{\rm D} (\chi^{\dagger}_{\rm L} \chi_{\rm R} + \chi^{\dagger}_{\rm R} \chi_{\rm L})  \, \nonumber \\
& + & (i h_{\rm L} \Phi {\chi}^T_{\rm L} \sigma_2 \chi_{\rm L} - i h_{\rm R} \Phi \chi^T_{\rm R} \sigma_2 \chi_{\rm R} + {\rm h.c.}) \, ,
\end{eqnarray}
where $\chi_{\rm L}$ and $\chi_{\rm R}$ are the left-handed and right-handed Weyl spinors associated with $\chi$. 

Before the FOPT, $\langle \Phi \rangle = 0$, and DM is a Dirac fermion of mass $m^0_\chi = m_{\rm D}$. After the FOPT, $\Phi$ acquires a nonzero vacuum expectation value that gives rise to Majorana masses $M_{\rm L} = h_{\rm L}  \langle \Phi \rangle$ and $M_{\rm R} = h_{\rm R} \langle \Phi \rangle$ for $\chi_{\rm L}$ and $\chi_{\rm R}$, respectively. The resulting mass matrix is
\begin{equation}
\label{eq:mass_matrix1}
{\cal M} = \begin{pmatrix}
  M_{\rm L} & m_{\rm D} \\
  m_{\rm D} & M_{\rm R}
\end{pmatrix} \, .
\end{equation}
Diagonalizing the mass matrix results in two Majorana fermions $\chi_1$ and $\chi_2$ with respective masses $m_1$ and $m_2$. Assuming that $\vert m_1 \vert < \vert m_2 \vert$, the DM particle will be $\chi_1$ and $m_\chi = m_1$. Depending on the values of $m_{\rm D}$, $M_{\rm L}$, and $M_{\rm R}$, one can have $m_\chi < m^0_\chi$ or $m_\chi > m^0_\chi$.  

Because DM is a Dirac fermion before the FOPT, calculations of the DM relic abundance via thermal freeze-out presented in Sec.~\ref{sec:relic_abundance} will remain unchanged. However, given that the DM particle at the present time is a Majorana fermion, calculations of DM--nucleon elastic scattering cross section, and the resulting bounds from direct detection on kinetic mixing presented in Sec.~\ref {sec:kinetic_mixing_constraints}, should be modified accordingly.     

The second model involves two Dirac fermions $\chi_1$ and $\chi_2$ and a complex scalar $\Phi$ with respective $U(1)^{\prime}$ charges $Q^{\prime}_{\chi_1} = - Q^{\prime}_{\chi_2}$ and $Q^{\prime}_\Phi = 2 Q^{\prime}_{\chi_1}$. The relevant terms in the Lagrangian are as follows:
\begin{eqnarray}
\label{eq:Lagrangian3}
{\cal L} & \supset &  - m_{\chi_1} {\bar \chi}_1 \chi_1 - m_{\chi_2} {\bar \chi}_2 \chi_2  \, \nonumber \\
& + & h \Phi {\bar \chi}_1 \chi_2 + h \Phi^* {\bar \chi}_2 \chi_1 \, .
\end{eqnarray}
Before the FOPT, $\langle \Phi \rangle = 0$ and the DM particle is the lighter of $\chi_1$ and $\chi_2$. Therefore, DM is a Dirac fermion and $m^0_\chi = {\rm min}(m_{\chi_1},m_{\chi_2})$. After the FOPT, $\langle \Phi \rangle \neq 0$, which results in mixing between $\chi_1$ and $\chi_2$ leading to the following mass matrix
\begin{equation}
\label{eq:mass_matrix2}
{\cal M} = \begin{pmatrix}
  m_{\chi_1} & m \\
  m & m_{\chi_2}
\end{pmatrix} \, , 
\end{equation}
where $m = h \langle \Phi \rangle$. Diagonalizing this matrix results in two Dirac fermions ${\tilde \chi}_1$ and ${\tilde \chi}_2$ with respective masses $m_1$ and $m_2$. Assuming that $\vert m_1 \vert < \vert m_2 \vert$, the DM particle will be ${\tilde \chi}_1$ and $m_\chi = m_1$. 

In this model, DM is a Dirac fermion both before and after the FOPT. Calculations of the DM relic abundance via thermal freeze-out presented in Sec.~\ref{sec:relic_abundance} will therefore remain unchanged. However, the DM particle at the present time is a different Dirac fermion that is a linear combination of $\chi_1$ and $\chi_2$. Given that $\chi_1$ and $\chi_2$ have opposite $U(1)^{\prime}$ charges, the DM--nucleon elastic scattering cross section and the resulting bounds from direct detection on kinetic mixing presented in Sec.~\ref{sec:kinetic_mixing_constraints} depend on the exact composition of DM. 

\section{Kinetic Mixing and $Z$--$Z'$ Mixing}
\label{app:kinetic_mixing}
Let $g_2$ and $g_Y$ be the SU(2)$_L$ and $U(1)_Y$ gauge couplings of the SM, with gauge fields $W^3_\mu$ and $B_\mu$, and let $\theta_W$ be the weak mixing angle, with $s_W = \sin(\theta_W)$, $c_W = \cos(\theta_W)$, and $\tan(\theta_W) = g_Y/g_2$.
The electromagnetic coupling is $e = g_2 s_W = g_Y c_W$, and we define the SM $Z$ coupling $g_Z \equiv e/(s_W c_W)$, so that $g_2 = g_Z c_W$ and $g_Y = g_Z s_W$.
We use $s_W^2 = 0.2312$, $m_Z = 91.19$~GeV, and $g_Z = 2 m_Z/v$ with $v = 246$~GeV.

A SM fermion $f$ of a given chirality has electric charge $Q$, weak isospin $T_3$ ($=0$ for right-handed fermions), and $U(1)'$ charge $Q'$ (zero in our toy model). Its gauge-covariant derivative contains
\begin{align}
    D_\mu &\supset -\ii \left[ e Q A_\mu + g_Z Q_Z Z_\mu + g' Q' Z'_\mu \right] , \notag \\
    Q_Z &\equiv T_3 - s_W^2 Q \,,
\end{align}
where $A_\mu = s_W W^3_\mu + c_W B_\mu$ and $Z_\mu = c_W W^3_\mu - s_W B_\mu$ are the photon and $Z$ fields before accounting for kinetic mixing.
The redefinition $(W^3, B, Z')^T = V (\hat W^3, \hat B, \hat Z')^T$ with
\begin{equation}
    V=\begin{pmatrix}
        1 & 0 & 0 \\
        0 & 1 & -\tan(\epsilon) \\
        0 & 0 & 1/\cos(\epsilon)
        \end{pmatrix}
\end{equation}
gives canonical kinetic terms. Defining $\hat A_\mu$ and $\hat Z_\mu$ from $\hat W^3_\mu$ and $\hat B_\mu$ in the same way as $A_\mu$ and $Z_\mu$, the fields above are related to the canonical ones by
\begin{equation}
    \begin{pmatrix} A \\ Z \\ Z' \end{pmatrix}
    = \begin{pmatrix}
        1 & 0 & -c_W\tan(\epsilon) \\
        0 & 1 & s_W\tan(\epsilon) \\
        0 & 0 & 1/\cos(\epsilon)
      \end{pmatrix}
    \begin{pmatrix} \hat A \\ \hat Z \\ \hat Z' \end{pmatrix}.
\end{equation}

Let $\overline m_Z$ and $\overline m_{Z'}$ be the Lagrangian mass parameters, $\mathcal{L} \supset \tfrac12 \overline m_Z^2 Z_\mu Z^\mu + \tfrac12 \overline m_{Z'}^2 Z'_\mu Z'^\mu$, with no Lagrangian mass mixing ($\Phi$ is a SM singlet in our toy model).
In terms of canonical fields the mass terms are $\tfrac12(\hat Z,\hat Z')\,\mathcal{M}^2(\hat Z,\hat Z')^T$ with
\begin{align}
    \mathcal{M}^2_{11} &= \overline m_Z^2 \,, \notag \\
    \mathcal{M}^2_{12} &= \overline m_Z^2\, s_W\tan(\epsilon) \,, \notag \\
    \mathcal{M}^2_{22} &= \frac{\overline m_{Z'}^2}{\cos(\epsilon)^2} + \overline m_Z^2\, s_W^2\tan(\epsilon)^2 \,.
\end{align}
This is diagonalized by $(\hat Z, \hat Z')^T = O\,(Z_1, Z_2)^T$, where
\begin{equation}
    O = \begin{pmatrix} \cos(\xi) & -\sin(\xi) \\ \sin(\xi) & \cos(\xi) \end{pmatrix},
    \qquad
    \tan(2\xi) = \frac{2\mathcal{M}^2_{12}}{\mathcal{M}^2_{11}-\mathcal{M}^2_{22}} \,,
\end{equation}
with $|\xi| < \pi/4$ so that $Z_1 \to Z$ and $Z_2 \to Z'$ as $\epsilon \to 0$.
Requiring the eigenvalues to equal the physical masses $m_Z$ (of $Z_1$) and $m_{Z'}$ (of $Z_2$) fixes
\begin{align}
    \overline m_Z^2 &= \frac{m_Z^2 + m_{Z'}^2 \mp \delta}{2\,[1+s_W^2\tan(\epsilon)^2]} \,, \notag \\
    \overline m_{Z'}^2 &= \frac{\cos(\epsilon)^2\, m_Z^2\, m_{Z'}^2}{\overline m_Z^2} \,, \notag \\
    \delta &\equiv \sqrt{(m_Z^2 - m_{Z'}^2)^2 
    - 4 s_W^2\tan(\epsilon)^2\, m_Z^2 m_{Z'}^2} \, ,
\end{align}
where the upper (lower) sign applies for $m_{Z'}>m_Z$ ($m_{Z'}<m_Z$), so that $\overline m_Z\to m_Z$ as $\epsilon\to0$.

Substituting into the covariant derivative, $D_\mu \supset -\ii (g^f_{Z_1} Z_{1\mu} + g^f_{Z_2} Z_{2\mu})$, where the photon coupling $eQ$ is unchanged and
\begin{align}
    g^f_{Z_1} &= -e\, c_W \sin(\xi)\tan(\epsilon)\, Q \notag \\
    &\quad + g_Z \left[\cos(\xi) + s_W\sin(\xi)\tan(\epsilon)\right] Q_Z \notag \\
    &\quad + g'\,\frac{\sin(\xi)}{\cos(\epsilon)}\, Q' \,, \\
    g^f_{Z_2} &= -e\, c_W \cos(\xi)\tan(\epsilon)\, Q \notag \\
    &\quad + g_Z \left[-\sin(\xi) + s_W\cos(\xi)\tan(\epsilon)\right] Q_Z \notag \\
    &\quad + g'\,\frac{\cos(\xi)}{\cos(\epsilon)}\, Q' \,.
\end{align}
For $Q'=0$ and $m_{Z'}\gg m_Z$, $\xi\to0$ and $g^f_{Z_2}\to-\tan(\epsilon)\, g_Y Y_f$ with $Y_f = Q - T_3$.
For $m_{Z'}\to0$, $\xi=\arctan[s_W\tan(\epsilon)]$, the $Q_Z$ term vanishes, and $g^f_{Z_2}=-\cos(\xi)\, c_W\, e\tan(\epsilon)\, Q$.

\section{Zero-Momentum Nucleon Couplings}
\label{app:direct_detection}
Direct detection involves momentum transfers $q$ far below the mediator masses, so the $\chi$--quark interaction can be replaced by a four-point contact interaction, obtained by integrating out the mediators at tree level.
We first illustrate this for a single heavy vector boson $X_\mu$ of mass $m_X$, coupled to the DM current $j_\chi^\mu \equiv \overline{\chi}\gamma^\mu\chi$ and a quark current $j_q^\mu \equiv \overline{q}\gamma^\mu q$ with strengths $g_X$ and $g_q$:
\begin{align}
    \mathcal{L} &= -\tfrac14 X_{\mu\nu}X^{\mu\nu} + \tfrac12 m_X^2 X_\mu X^\mu + X_\mu J^\mu \, , \\
    J^\mu &\equiv g_X j_\chi^\mu + g_q j_q^\mu \, .
\end{align}
For $|q^2| \ll m_X^2$, the kinetic term, of order $q^2 X^2$, is negligible next to the mass term, and the equation of motion reduces to $m_X^2 X^\mu = -J^\mu$.
Substituting it back gives
\begin{equation}
    \mathcal{L}_\mathrm{eff} = -\frac{J_\mu J^\mu}{2 m_X^2}
    \supset -\frac{g_X g_q}{m_X^2}\, j_{\chi\mu}\, j_q^\mu \, ,
\end{equation}
up to corrections of relative order $q^2/m_X^2$.
The contact coefficient is the product of the two couplings and the zero-momentum propagator $1/m_X^2$.

Our mediators $\hat Z$ and $\hat Z'$ mix, so we collect them into $\mathcal{Z}_\mu \equiv (\hat Z_\mu, \hat Z'_\mu)^T$, whose mass terms are $\tfrac12 \mathcal{Z}^T \mathcal{M}^2 \mathcal{Z}$ (Appendix~\ref{app:kinetic_mixing}).
A species $\psi$ couples through $D_\mu \supset -\ii\, c_\psi^T \mathcal{Z}_\mu$, where $c_\psi$ is the two-component vector of its couplings to $(\hat Z, \hat Z')$.
Then $\mathcal{L} \supset \mathcal{Z}_\mu^T J^\mu$ with $J^\mu \equiv c_\chi j_\chi^\mu + c_q j_q^\mu$, and the same steps give $\mathcal{M}^2 \mathcal{Z}^\mu = -J^\mu$ and $\mathcal{L}_\mathrm{eff} = -\tfrac12 J^T \mathcal{M}^{-2} J$.
Its DM--quark term is $-f_q\, j_{\chi\mu} j_q^\mu$ with
\begin{equation}
    \label{eq:f_q_matrix}
    f_q = c_\chi^T \mathcal{M}^{-2} c_q \, .
\end{equation}
The inverse mass matrix $\mathcal{M}^{-2}$ is the zero-momentum propagator of the mixed system.

The DM carries only $U(1)'$ charge and $Z' = \hat Z'/\cos(\epsilon)$, so $c_\chi = (0,\, g' Q'_\chi/\cos(\epsilon))^T$.
For a quark $q$, let $Q^q$ be its electromagnetic charge and $T_3^q = \pm\tfrac12$ the weak isospin of $q_L$.
The vector current involves the average over the two chiralities, $Q_Z^q = \tfrac12 T_3^q - s_W^2 Q^q$ and $Y^q = Q^q - \tfrac12 T_3^q$.
Substituting the field relations of Appendix~\ref{app:kinetic_mixing} into the covariant derivative, with $Q'=0$ for SM fermions, gives
\begin{align}
    c_q &= \begin{pmatrix}
        g_Z Q_Z^q \\
        -e\, c_W \tan(\epsilon)\, Q^q + g_Z s_W \tan(\epsilon)\, Q_Z^q
    \end{pmatrix} \notag \\
    &= \begin{pmatrix} g_Z Q_Z^q \\ -g_Y \tan(\epsilon)\, Y^q \end{pmatrix} ,
\end{align}
where we used $e = g_Y c_W$ and $g_Z s_W = g_Y$.
The canonical $\hat Z'$ thus couples to the hypercharge current, as expected since it is $B$ that mixes with $Z'$.
The photon $\hat A$ couples to the quark with $e Q^q$ but not to $\chi$, and it does not mix with $\hat Z'$ in the canonical basis, so no photon is exchanged.

With $\det(\mathcal{M}^2) = \overline m_Z^2\, \overline m_{Z'}^2/\cos(\epsilon)^2$, inverting the matrix of Appendix~\ref{app:kinetic_mixing} gives
\begin{align}
    (\mathcal{M}^{-2})_{22} &= \frac{\mathcal{M}^2_{11}}{\det(\mathcal{M}^2)}
    = \frac{\cos(\epsilon)^2}{\overline m_{Z'}^2} \, , \notag \\
    (\mathcal{M}^{-2})_{12} &= -\frac{\mathcal{M}^2_{12}}{\det(\mathcal{M}^2)}
    = -s_W\tan(\epsilon)\, (\mathcal{M}^{-2})_{22} \, ,
\end{align}
independent of $\overline m_Z$.
Contracting Eq.~\eqref{eq:f_q_matrix} and using $(\mathcal{M}^{-2})_{12} = -s_W\tan(\epsilon)(\mathcal{M}^{-2})_{22}$,
\begin{align}
    f_q &= \frac{g' Q'_\chi}{\cos(\epsilon)}\,(\mathcal{M}^{-2})_{22}\tan(\epsilon)
    \left[ -s_W g_Z Q_Z^q - g_Y Y^q \right] \notag \\
    &= -\frac{g' Q'_\chi\, e\, c_W \sin(\epsilon)}{\overline m_{Z'}^2}\, Q^q \, ,
\end{align}
because the bracket is $-g_Y (Q_Z^q + Y^q) = -g_Y c_W^2 Q^q = -e\, c_W Q^q$, with $Q_Z^q + Y^q = (1 - s_W^2) Q^q$ independent of $T_3^q$.
The weak-isospin dependence cancels, and the $Z'$ therefore couples to quarks only through their electric charge, like a dark photon with mixing $\epsilon\, c_W$.

Finally, the vector current is conserved, so at zero momentum transfer its nucleon $S$-matrix element counts the net number of each quark flavor, i.e.\ only valence quarks: $f_p = 2 f_u + f_d$ and $f_n = f_u + 2 f_d$~\cite{Frandsen:2011cg}.
Since $f_q \propto Q^q$, these are proportional to the nucleon's electric charge, $2Q^u + Q^d = 1$ for the proton and $Q^u + 2Q^d = 0$ for the neutron, which gives Eqs.~\eqref{eq:nucleon_couplings}.
In particular $f_n = 0$ because the neutron is electrically neutral.
This is the limit $\delta m^2 \to 0$ of Eq.~(20) in Ref.~\cite{Frandsen:2011cg}.

The same cancellation applies to spin-dependent scattering.
For an axial DM coupling $g' Q'^A_\chi$ and the axial quark current, only $\hat Z$ and $\hat Z'$ contribute (the photon is purely vectorial), with couplings $c^A_q = g_Z Q_Z^{q,A}\,(1,\, s_W\tan(\epsilon))^T$, where $Q_Z^{q,A} \equiv -T_3^q/2$ is the axial part of $Q_Z$.
The coefficient is then proportional to $(\mathcal{M}^{-2})_{12} + s_W\tan(\epsilon)(\mathcal{M}^{-2})_{22} = 0$, so spin-dependent scattering vanishes at $q^2 = 0$.

\section{Gravitational-Wave Spectral Fits}
\label{app:GW}

We compute GW spectra with the same fits as Ref.~\cite{Allahverdi:2024ofe}, reproduced here. We write $H_\mathrm{reh} \equiv H(T_\mathrm{reh})$ and $g_* \equiv g_*(T_\mathrm{reh})$ below, with the SM contributions to $g_*$ taken from Ref.~\cite{Borsanyi:2016ksw}. The total spectrum is the sum
\begin{equation}
    \label{eq:total_GW_spectrum}
    h^2\Omega_\mathrm{GW}(f) = h^2\Omega_\mathrm{sw}(f) + h^2\Omega_\mathrm{col}(f) + h^2\Omega_\mathrm{turb}(f)
\end{equation}
of contributions from sound waves, bubble collisions, and turbulence~\cite{Caprini:2015zlo}, where $\Omega(f) \equiv \mathrm{d}\Omega/\mathrm{d}\ln f$ and $\Omega = \rho/\rho_c$. Here $h$ is the dimensionless Hubble constant today.

The sound-wave contribution is
\begin{equation}
    \label{eq:sound_wave_GW_contribution}
    \begin{split}
        h^2 \Omega_\mathrm{sw}(f) &= 3 \times 2.65 \times 10^{-6}
        \left[ \frac{H_\mathrm{reh}}{\beta} \right]
        \left[ \frac{\kappa_\mathrm{sw} \alpha}{1+\alpha} \right]^2
        \left[ \frac{100}{g_*} \right]^{1/3} \\
        & \quad \times v_w \left[ \frac{f}{f_\mathrm{sw}} \right]^3
        \left[ \frac{7}{4 + 3(f/f_\mathrm{sw})^2} \right]^{7/2}
        H_\mathrm{reh}\tau_\mathrm{sw} \, , \\
        f_\mathrm{sw} &= \frac{1.15}{v_w} \left[ \frac{\beta}{H_\mathrm{reh}} \right] h_* \, , \\
        h_* &= 1.65 \times 10^{-5} \, \mathrm{Hz}
        \left[ \frac{T_\mathrm{reh}}{100 \, \mathrm{GeV}} \right]
        \left[ \frac{g_*}{100} \right]^{1/6} \, .
    \end{split}
\end{equation}
The prefactor of 3 follows the erratum of Ref.~\cite{Hindmarsh:2017gnf}, and $h_*$ redshifts the peak frequency to today assuming adiabatic expansion of a radiation-dominated Universe. The factor $H_\mathrm{reh}\tau_\mathrm{sw}$ accounts for the finite lifetime of sound waves as a GW source~\cite{Ellis:2020awk, Guo:2020grp},
\begin{equation}
    \label{eq:shock_time_suppression}
    \begin{split}
        H_\mathrm{reh}\tau_\mathrm{sw} &= \min[1, H_\mathrm{reh}\tau_\mathrm{sh}] \, , \\
        H_\mathrm{reh}\tau_\mathrm{sh} &\approx (8\pi)^{1/3} v_w
        \left( \frac{\beta}{H_\mathrm{reh}} \right)^{-1}
        \left( \frac{3 \kappa_\mathrm{sw} \alpha}{4(1+\alpha)} \right)^{-1/2} \, .
    \end{split}
\end{equation}

The contribution from magnetohydrodynamic turbulence is~\cite{Ellis:2020awk}
\begin{equation}
    \label{eq:MHD_turbulence_GW_contribution}
    \begin{split}
        h^2 \Omega_\mathrm{turb}(f) &= 3.35 \times 10^{-4}
        \left[ \frac{H_\mathrm{reh}}{\beta} \right]
        \left[ \frac{\kappa_\mathrm{turb} \alpha}{1+\alpha} \right]^{3/2}
        \left[ \frac{100}{g_*} \right]^{1/3}
         \\
        & \quad \times v_w \frac{\left[ 1 - H_\mathrm{reh}\tau_\mathrm{sw} \right](f/f_\mathrm{turb})^3}{[1+(f/f_\mathrm{turb})]^{11/3} [1+8\pi f/h_*]} \, , \\
        f_\mathrm{turb} &= \frac{1.64}{v_w} \left[ \frac{\beta}{H_\mathrm{reh}} \right] h_* \, .
    \end{split}
\end{equation}

For strongly supercooled transitions we use the lattice results of Ref.~\cite{Lewicki:2020jiv} for bubble collisions,
\begin{equation}
    \label{eq:bubble_wall_collisions_GW_contribution}
    \begin{split}
        h^2 \Omega_\mathrm{col}(f) &= 1.67 \times 10^{-5}
        \left[ \frac{H_\mathrm{reh}}{\beta} \right]^2
        \left[ \frac{\kappa_\mathrm{col} \alpha}{1+\alpha} \right]^2
        \left[ \frac{100}{g_*} \right]^{1/3}
        \\
        & \quad \times \frac{1 + \left(\frac{0.81}{0.13}\frac{f}{f_\mathrm{col}}\right)^{d-a}}
        {1 + \left(\frac{0.81}{0.13}\right)^{d-a}}
        \\
        & \quad \times \frac{3.63 \times 10^{-2} \, (a+b)^{c}}
        {\left[b\left(f/f_\mathrm{col}\right)^{-a/c} + a\left(f/f_\mathrm{col}\right)^{b/c} \right]^{c}} \, , \\
        f_\mathrm{col} &= \frac{0.81}{2\pi} \left[ \frac{\beta}{H_\mathrm{reh}} \right] h_* \, ,
    \end{split}
\end{equation}
with $a = 2.54$, $b = 2.24$, $c = 2.30$, and $d = 0.93$.

The efficiency factors $\kappa_i$ give the fraction of the released latent heat transferred into bulk fluid motion (sw), turbulence (turb), and the kinetic energy of the bubble walls (col). We obtain $\kappa_\mathrm{sw} = \kappa_\mathrm{sw}(\alpha, v_w)$ from the numerical fits of Ref.~\cite{Espinosa:2010hh}, evaluated at the $\alpha$ and $v_w = 1$ of each benchmark.
Simulations find the power in transverse modes of the plasma velocity to be at most $5$--$10\%$ of that in longitudinal modes~\cite{Hindmarsh:2015qta}, and we conservatively take $\kappa_\mathrm{turb} = 0.05\,\kappa_\mathrm{sw}$. Assuming all latent heat is distributed among these three sources, $\kappa_\mathrm{col}$ follows from $\kappa_\mathrm{sw} + \kappa_\mathrm{turb} + \kappa_\mathrm{col} = 1$.

\bibliography{main}
\end{document}